\documentclass[aps,prc,10pt,twocolumn,amsmath,amssymb,superscriptaddress,floatfix,nofootinbib]{revtex4-2}
\usepackage{amsmath}
\usepackage{graphicx}
\usepackage{bm}
\usepackage{booktabs}
\usepackage{array}
\usepackage{mathtools}
\usepackage{xcolor}
\usepackage{tikz}
\usepackage[colorlinks=true, citecolor=blue, linkcolor=blue, urlcolor=blue]{hyperref}

\graphicspath{{./Fig/}{./Paper-Fig/}{./}}

\begin{document}

\title{
Deformation-induced sign reversal of $D$-meson elliptic flow in U+U collisions at RHIC
}
\author{Jiamin Liu}
\email{liujiamin@tju.edu.cn}
\affiliation{Department of Physics, Tianjin University, Tianjin 300350, China}

\author{Yunpeng Liu}
\email{yunpeng.liu@tju.edu.cn}
\affiliation{Department of Physics, Tianjin University, Tianjin 300350, China}

\author{Baoyi Chen}
\email{baoyi.chen@tju.edu.cn}
\affiliation{Department of Physics, Tianjin University, Tianjin 300350, China}


\begin{abstract}
We investigate the diffusion of charm quarks in the anisotropic
quark--gluon plasma (QGP) created in U+U collisions at
$\sqrt{s_{NN}}=193$~GeV, with particular emphasis on the information
about the initial nuclear geometry that is encoded in $D$-meson
observables. The propagation of the charm quarks through the medium is described by Langevin dynamics, followed by their hadronization into $D$ mesons. To isolate the effect of nuclear deformation, we compare collisions of spherical nuclei with triaxially deformed configurations of triaxiality parameter $\gamma=0^\circ$, $30^\circ$, and $60^\circ$, at fixed impact parameter and nuclear orientations. In central collisions, varying $\gamma$ reverses the sign of the initial eccentricity and, correspondingly, induces a sign change in the reaction-plane elliptic flow, $v_2$, of the $D$ mesons, whereas the nuclear modification factor, $R_{AA}$, turns out to be rather insensitive to the nuclear configuration. We find that the calculated $v_2$ depends approximately linearly on the initial eccentricity over a wide range of intermediate transverse momenta in central and mid-central collisions, while this correlation weakens toward peripheral collisions. Our
results identify the signed elliptic flow of $D$ mesons as a sensitive probe of how the intrinsic geometry of deformed nuclei is transmitted through the expanding QGP.

\end{abstract}

\maketitle

\section{Introduction}
\label{sec:intro}

The expansion of the quark--gluon plasma (QGP) converts spatial anisotropies of the colliding nuclei into momentum anisotropies of the emitted particles. This geometry-to-momentum response renders azimuthal flow observables, notably the elliptic flow $v_2$, a prime tool for constraining the initial conditions of the fireball created in ultrarelativistic heavy-ion collisions. In collisions of deformed nuclei, the initial geometry is controlled not only by the impact parameter and event-by-event density fluctuations, but also by the intrinsic nuclear shape and its orientation relative to the beam axis and the reaction plane. Glauber-model and hydrodynamic studies have demonstrated a pronounced sensitivity of bulk-flow observables to quadrupole and triaxial deformations~\cite{Giacalone2020,GiacaloneJiaZhang2021,Jia2022,Bally2022,DeformationUU2023}. Complementary investigations have exploited flow fluctuations and their distributions, differential radial flow, and isobar systematics to disentangle shape effects from those of the nuclear
skin~\cite{NuclearFlowFluctuations2026,FlowDistribution2023,NuclearRadialFlow2026,NuclearSkin2023}. Most recently, STAR measurements have established a direct link between high-energy flow data and nuclear imaging~\cite{STARShape2024,STARUShape2025}.

Collisions of uranium nuclei ($^{238}$U) provide a particularly suitable testing ground for this program, as their ground-state densities carry sizable quadrupole and hexadecapole
deformations~\cite{Shou2015,Ryssens2023,XuZhaoWang2024}. Measurements in U+U collisions at RHIC have indeed revealed characteristic modifications of azimuthal anisotropies relative to Au+Au collisions~\cite{STARUUFlow2015}, and subsequent hydrodynamic and transport calculations have clarified how the nuclear density parameters and the collision orientation affect the initial overlap geometry and its conversion into bulk flow~\cite{Ryssens2023,WangChenXuZhao2024,FortierJeonGale2025}. {Recent studies have further investigated the sensitivity of triangular flow to octupole correlations in $^{238}\mathrm{U}$ ~\cite{ZhangJia2026Octupole} and the dependence of flow ratios between U+U and Au+Au collisions on the nuclear density profiles~\cite{LiXuZhangMa2026Density}.} These studies have focused on light hadrons, which constitute the bulk of the medium and closely follow its collective motion. How geometric information is transmitted to heavy-flavor particles, which are produced prior to the formation of the QGP and generally do not reach full kinetic equilibrium with it, remains largely unexplored.

Heavy-flavor quarks are predominantly produced in primordial hard scatterings and subsequently diffuse through the expanding medium. Owing to their large mass, their momentum-relaxation time is long compared to that of the bulk partons, so that their final momentum distributions retain a memory of the interaction history~\cite{MooreTeaney2005,PrinoRapp2016,HeavyQuarkDiffusionReview2023}. At low and intermediate transverse momentum ($p_T$), this dynamics is well described as Brownian motion, implemented through Langevin equations with drag and momentum-diffusion coefficients~\cite{MooreTeaney2005,CaoQinBass2013,PrinoRapp2016}. The magnitude as well as the quark-mass and temperature dependence of the heavy-quark diffusion coefficient are increasingly constrained by lattice-QCD calculations~\cite{LatticeHQDiffusion2023,LatticeHQMass2024,LatticeHQTemperature2025}. The nuclear modification factor $R_{AA}$ of $D$ mesons characterizes the overall level of medium modification of the momentum spectrum, while the elliptic flow coefficient $v_2$ measures its anisotropic component. In addition, recombination with thermalized light quarks constitutes a medium-dependent contribution to charmed-hadron spectra and elliptic flow~\cite{GrecoKoRapp2004,HeFriesRapp2012}. On the experimental side, STAR measurements of $D$ production in Au+Au collisions have established both a strong suppression at high $p_T$ of the yield and a sizable elliptic anisotropy~\cite{STARDRaa2014,STARAuAuD0RAA2019,STARDv22017}.

The connection between heavy-flavor flow and the initial geometry has been investigated through event-by-event correlations of $D$ mesons with soft hadrons~\cite{Prado2017}, the response of heavy-flavor flow to initial-geometry fluctuations~\cite{ZhangSongMa2025}, and higher-harmonic $D$-meson flow in fluctuating events~\cite{TangEtAl2026TriangularD}. Nuclear
deformation offers a complementary, and in a well-defined sense cleaner, access to this connection: at fixed impact parameter and orientation, varying the intrinsic shape modifies the initial eccentricity while leaving the heavy-quark transport coefficients unchanged. In the quarkonium sector, deformation and orientation effects on elliptic flow have been traced to path-dependent survival probabilities~\cite{LiuYangChen2026}, and related
studies have addressed higher-harmonic and directed flow, anisotropic-flow systematics, and hadronic-phase
effects~\cite{ZhaoChenZhuang2022Triangular,ChenEtAl2020Directed,LiChen2022Anisotropic,ChenJiangLiu2021Hadronic}.
Open charm probes the medium response in a different way. Charm quarks continuously exchange momentum with the QGP until they hadronize, so it is still an open question how closely the elliptic flow of $D$ mesons follows the deformation-induced change of the initial eccentricity, and how this response varies with transverse momentum and collision centrality.

In this work, we calculate the $D$ nuclear modification factor and elliptic flow in U+U collisions at $\sqrt{s_{NN}}=193$~GeV within a framework that combines relativistic hydrodynamics for the bulk medium with Langevin dynamics for charm-quark diffusion. Deformed Woods--Saxon densities within a two-component optical Glauber model are used to generate smooth initial entropy profiles and charm-quark initial spatial densities. The medium evolution is simulated with MUSIC package, charm quarks are propagated through the fireball using Langevin dynamics, and hadronization is modeled through a coalescence process. Using this framework, we examine the $D$-meson elliptic flow in detail for different nuclear shapes and compare the results against the spherical baseline in U+U collisions.

\section{Theoretical framework}\label{sec:model}

\subsection{Nuclear geometry and bulk medium}\label{subsec:glauber}

The intrinsic density of a uranium nucleus is modeled by a deformed Woods--Saxon profile~\cite{Shou2015},
\begin{equation}\label{eq:woods}
 \rho_A(r',\theta',\phi';\gamma)=\frac{\rho_{0,A}}{1+\exp\!\left[\frac{r'-R_A(\theta',\phi';\gamma)}{a_A}\right]},
\end{equation}
where the primed coordinates refer to the body-fixed frame. Following the deformation convention employed in Ref.~\cite{LiuYangChen2026}, we parametrize the surface as
\begin{equation}\label{eq:radius}
\begin{aligned}
R_A(\theta',\phi';\gamma)
= R_{0,A}\Bigl[&
1+\beta_4Y_{40}(\theta',\phi')
\\
&+\beta_2\cos\gamma\,Y_{20}(\theta',\phi')
\\
&+\beta_2\sin\gamma\,Y_{22}^{(c)}(\theta',\phi')
\Bigr].
\end{aligned}
\end{equation}
Here $\beta_2$ and $\beta_4$ denote the quadrupole and hexadecapole deformation parameters, respectively, and $\gamma$ characterizes the quadrupole triaxiality. The real spherical harmonic is defined as
$Y_{22}^{(c)}=(Y_{22}+Y_{2,-2})/\sqrt{2}
=\sqrt{15/(16\pi)}\sin^2\theta'\cos(2\phi')$.  For uranium, we use $R_{0,U}=6.81$~fm, $a_U=0.55$~fm, $\beta_2=0.28$, and $\beta_4=0.093$. The normalization constant
$\rho_{0,U}$ is determined for each configuration from $\int d^3r'\,\rho_U=238$. The spherical reference is obtained by setting
$\beta_2=\beta_4=0$, while the deformed configurations correspond to
$\gamma=0^\circ$, $30^\circ$, and $60^\circ$.

Throughout this comparison, both nuclei have fixed intrinsic axes aligned with the collision frame, and the calculations employ smooth optical-Glauber profiles. Varying $\gamma$ at fixed impact parameter therefore defines a controlled geometry scan.
The nuclear thickness function is defined as
$T_A(\bm{x}_T;\gamma)=\int dz\,\rho_A(\bm{x}_T,z;\gamma)$.
With the impact parameter along the $x$ axis, the nuclear overlap is $T_{AB}(\bm b;\gamma)=\int d^2x_T\,T_A(\bm{x}_T+\bm b/2;\gamma)T_B(\bm{x}_T-\bm b/2;\gamma)$. With the new definition of the thickness function, the number of binary collisions $n_{\rm coll}$ and the participants $n_{\rm part}$ can be calculated, which will be used for the initialization of the bulk medium and the heavy quarks.

We characterize the initial transverse geometry by the signed reaction-plane eccentricity,
\begin{equation}\label{eq:eps}
\varepsilon_2=\frac{\langle(y-\bar y)^2\rangle_s-\langle(x-\bar x)^2\rangle_s}{\langle(y-\bar y)^2\rangle_s+\langle(x-\bar x)^2\rangle_s},
\end{equation}
where $\langle f\rangle_s=\int\mathrm{d}^2x_T\,f(\bm x_T)s(\bm x_T)/\int\mathrm{d}^2x_T\,s(\bm x_T)$, and $(\bar x,\bar y)$ is the entropy-weighted centroid. $s({\bf x}_T)$ is the entropy density. With our convention, $\varepsilon_2>0$ corresponds to a larger second moment along $y$, while a distribution elongated along $x$ yields $\varepsilon_2<0$. Unlike the magnitude of the participant eccentricity, this signed quantity can change sign without redefining the reference axis.

For a smooth, pressure-driven expansion, $\varepsilon_2>0$ corresponds to a shorter spatial extent along $x$ and hence, on average, stronger in-plane acceleration and positive reaction-plane $v_2$. This correspondence reverses for $\varepsilon_2<0$. Heavy quarks need not follow the bulk response instantaneously: their finite relaxation rate implies that the final anisotropy accumulates over the transport history rather than simply tracking the initial geometry~\cite{PrinoRapp2016,Nahrgang2015}.

\begin{figure}[t]
\centering
\includegraphics[width=\linewidth]{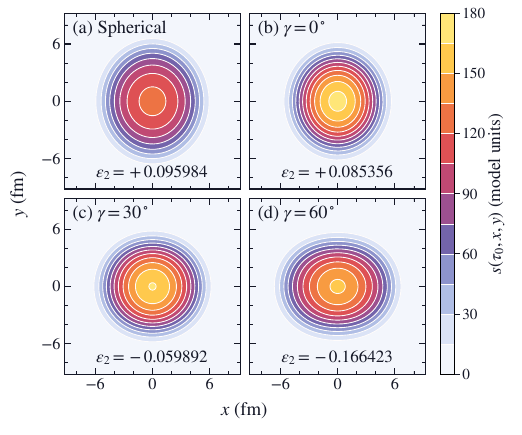}
\caption{Transverse entropy-density profiles for the spherical reference and three deformed uranium configurations with $\gamma=0^\circ$, $30^\circ$, and $60^\circ$ at $0$--$10\%$ centrality. The corresponding signed reaction-plane eccentricities $\varepsilon_2$ are indicated beneath each panel.}
\label{fig:entropy_profiles}
\end{figure}

Figure~\ref{fig:entropy_profiles} shows the initial transverse entropy-density distributions for the four nuclear configurations at $0$--$10\%$ centrality. The spherical reference gives $\varepsilon_2=0.0959$, compared with $0.0853$ for $\gamma=0^\circ$. For $\gamma=30^\circ$ and $60^\circ$, the eccentricity becomes negative, reaching $-0.0598$ and $-0.166$, respectively. This sign reversal indicates that the transverse distribution changes from being elongated along the $y$ direction to being elongated along the $x$ direction, while the reaction plane remains fixed.

\begin{table}[t]
\caption{Signed initial reaction-plane eccentricities $\varepsilon_2$ for the spherical reference and three deformed uranium configurations. }
\label{tab:eps_values}
\footnotesize
\setlength{\tabcolsep}{3pt}
\begin{ruledtabular}
\begin{tabular}{lrrrr}
Centrality & Spherical & $\gamma=0^\circ$ & $30^\circ$ & $60^\circ$\\
\hline
$0$--$10\%$ & 0.0959 & 0.0853 & $-0.0598$ & $-0.166$\\
$10$--$40\%$ & 0.290 & 0.268 & 0.124 & 0.0188\\
$40$--$80\%$ & 0.428 & 0.372 & 0.296 & 0.235\\
\end{tabular}
\end{ruledtabular}
\end{table}

Table~\ref{tab:eps_values} summarizes the eccentricities at the three representative impact parameters. At $b=7.7$~fm, all four configurations retain positive eccentricities, although the value for $\gamma=60^\circ$ decreases to $0.0188$. At $b=11.8$~fm, the eccentricities remain positive, ranging from $0.235$ to $0.428$. These results show that the influence of nuclear deformation depends strongly on the impact parameter. In central collisions, the intrinsic deformation can reverse the sign of the spatial anisotropy, whereas the geometric asymmetry associated with finite impact parameter favors positive eccentricities in more peripheral collisions.
These eccentricities characterize the four smooth configurations used in the controlled scan. In an event-by-event calculation, density fluctuations and random nuclear orientations would broaden the eccentricity distribution and could obscure the sign relation at the level of individual events~\cite{Niemi2013,Giacalone2020}.

For the Au+Au benchmark at $\sqrt{s_{NN}}=200$~GeV, we use a spherical Woods--Saxon density with $R_{\rm Au}=6.3$~fm and $a_{\rm Au}=0.535$~fm. The initial charm-quark momentum distribution is sampled from the same FONLL-based $200$~GeV reference used for U+U~\cite{CacciariNasonVogt2005}, with STAR $pp$ measurements providing an experimental baseline for charm production~\cite{STARppD0PRD2012}. The medium evolution is provided by the corresponding MUSIC background. The same charm-quark transport coefficients and coalescence prescription are employed in both systems, allowing the Au+Au results to serve as a benchmark before examining nuclear deformation effects in U+U collisions.

The medium evolution is described by boost-invariant (2+1)-dimensional viscous hydrodynamics using MUSIC~\cite{Schenke2010,Schenke2011,Paquet2016}. The energy--momentum conservation equations are
\begin{equation}\label{eq:hydro}
\nabla_\mu T^{\mu\nu}=0,
\end{equation}
where $T^{\mu\nu}$ is the energy-momentum tensor. We employ the s95p-v1 equation of state~\cite{HuovinenPetreczky2010} with a constant shear-viscosity-to-entropy-density ratio $\eta/s=0.08$. The freeze-out energy density is set to $e_{\rm fo}=0.18$~GeV/fm$^3$. Respective bulk medium evolutions are generated for Au+Au and U+U collisions with proper initial conditions, which will be used for heavy quark evolutions.

\subsection{Heavy quark dynamics}
\label{subsec:langevin}

The evolution of charm quarks in the expanding medium is described by the Langevin equation~\cite{MooreTeaney2005,CaoQinBass2013,ChenJiang2022,ChenYang2024,FanEtAl2026PINN}. Related work has investigated data-driven extraction of diffusion coefficients~\cite{Xu:2017obm,GuoLiChen2023ML}, open-quantum-system treatments of thermalization, and bottom-quark energy loss~\cite{XieChen2023OpenQuantum,YangEtAl2023Bottom},
\begin{equation}\label{eq:lang}
\frac{d\bm p}{dt}=-\eta_D\bm p+\bm\xi,
\end{equation}
where $\eta_D$ and $\boldsymbol{\xi}$ denote the drag coefficient and stochastic force, respectively. The random force is assumed to be Gaussian white noise, satisfying
\begin{equation}\label{eq:noise}
\langle\xi_i(t)\xi_j(t')\rangle
=\kappa\delta_{ij}\delta(t-t'),
\end{equation}
where $i,j=x,y$ and $\kappa$ is the momentum diffusion coefficient. The drag coefficient is determined by the fluctuation--dissipation relation,
$\eta_D=\frac{\kappa}{2TE}$ with $E=\sqrt{m_c^2+\bm p^2}$. The spatial and momentum diffusion coefficient is connected via 
$D_s\kappa=2T^2$. We take $m_c=1.5$~GeV and use $2\pi TD_s=1.0$~\cite{He:2012df} for charm quarks in the QGP and an effective value of $8.0$ for $D$ mesons in hadronic phase at $T<T_c$. The transport evolution of $D$ mesons terminates at $T_{\rm fo}=0.135$~GeV.

At the critical temperature, charm quarks hadronize by coalescing with thermal light quarks from the QGP medium~\cite{GrecoKoRapp2004,HeFriesRapp2012,
ChenJiang2022,ChenYang2024}. The momenta of the light quarks are sampled from a Fermi--Dirac distribution using a constituent light-quark mass of $m_q=0.3$~GeV. The coalescence probability is evaluated from the Wigner function of the $D$ meson, which is approximated by a Gaussian with a width parameter of $\sigma_D=0.54$~fm. More comprehensive treatments of in-medium and sequential heavy-quark hadronization can be found in Refs.~\cite{BeraudoEtAl2022,ZhaoEtAl2024Hadronization,XuZhuang2026}.

The nuclear modification factor is defined as
\begin{equation}
R_{AA}(p_T)=\frac{1}{\langle T_{AA}\rangle}
\frac{dN_{AA}/dp_T}{d\sigma_{pp}/dp_T},
\end{equation}
where $dN_{AA}/dp_T$ is the per-event transverse-momentum spectrum in nucleus--nucleus collisions, $d\sigma_{pp}/dp_T$ is the corresponding differential cross section in $pp$ collisions, and $\langle T_{AA}\rangle$ is the nuclear overlap function averaged over the considered centrality class.

The elliptic flow coefficient of $D$ mesons is calculated relative to the reaction plane,
\begin{equation}\label{eq:v2}
v_{2}(p_T)
=\left\langle
\cos[2(\phi-\Psi)]
\right\rangle_{p_T},
\end{equation}
where $\phi$ and $\Psi$ denote the azimuthal angles of the $D$ meson momentum and the reaction plane, respectively.

To investigate the response of $D$ elliptic flow to the initial nuclear geometry, we examine its dependence on the initial eccentricity through a linear relation,
\begin{equation}\label{eq:fit}
v_2(p_T;\gamma,b)
=k_2(p_T;b)\varepsilon_2(\gamma,b)
+c_0(p_T;b),
\end{equation}
where $k_2$ and $c_0$ are the corresponding parameters. At each impact parameter, an unweighted fit uses the spherical reference and the three deformed configurations. The slope $k_2$ characterizes the local geometric response within this set of calculations, while $c_0$ is an extrapolation to $\varepsilon_2=0$. Because changing $\gamma$ also modifies the medium size, density, and lifetime, Eq.~\eqref{eq:fit} is a descriptive parameterization rather than a universal eccentricity-scaling law. 
{The same procedure is applied independently in each $p_T$ bin and to the yield-weighted integrated elliptic flow,
\begin{equation}
\bar{v}_2=\frac{\sum_j N_j v_{2,j}}{\sum_j N_j},
\end{equation}
where $N_j$ is the $D$-meson yield in the $j$th momentum bin within $0\leq p_T<5.2$~GeV/$c$. The quality of the linear fit is quantified by the coefficient of determination,
\begin{equation}
R^2=1-\frac{\sum_{i=1}^{4}(y_i-\hat{y}_i)^2}
{\sum_{i=1}^{4}(y_i-\bar{y})^2},
\end{equation}
where $y_i$ and $\hat{y}_i$ denote the calculated and fitted elliptic flow, respectively, and $\bar{y}$ is the mean of the calculated values over the four nuclear configurations. A value of $R^2$ close to unity indicates a strong linear correlation between $v_2$ and $\varepsilon_2$.}

\section{Results and discussion}
\label{sec:results}

\subsection{Benchmark against Au+Au collisions at 200 GeV}
\label{subsec:auau_benchmark}

We first benchmark our charm-quark transport calculation in $10$--$40\%$ central Au+Au collisions at $\sqrt{s_{NN}}=200$~GeV, where STAR measurements of the $D$-meson nuclear modification factor and elliptic flow provide an empirical reference for the subsequent U+U study. The calculation employs a spherical gold-nucleus density together with the same transport and hadronization parameters used for U+U collisions.

\begin{figure}[htp]
\centering

\begin{tikzpicture}
\node[inner sep=0] (img) {
    \includegraphics[width=\linewidth]
    {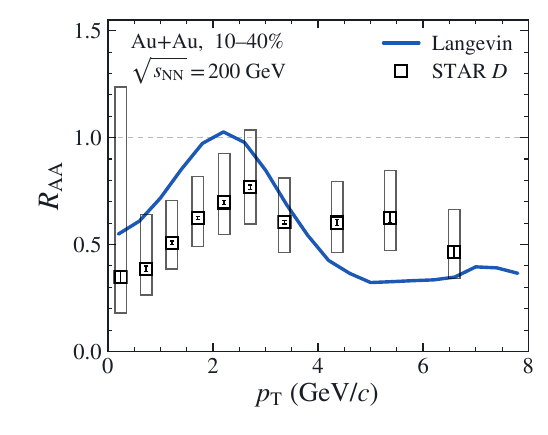}
};
\node[
    anchor=north west,
    xshift=2mm,
    yshift=-2mm,
    font=\small\bfseries
] at (img.north west) {(a)};
\end{tikzpicture}

\par\vspace{2mm}

\begin{tikzpicture}
\node[inner sep=0] (img) {
    \includegraphics[width=\linewidth]
    {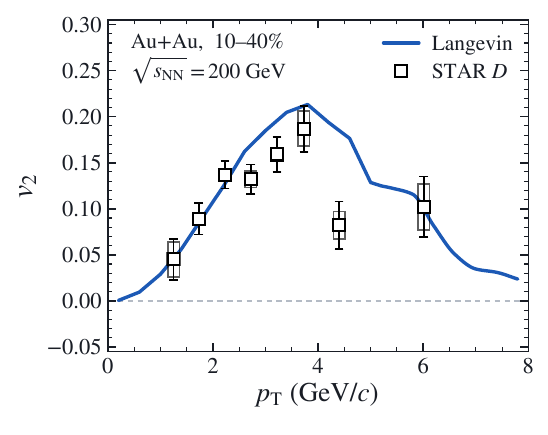}
};
\node[
    anchor=north west,
    xshift=2mm,
    yshift=-2mm,
    font=\small\bfseries
] at (img.north west) {(b)};
\end{tikzpicture}

\caption{Nuclear modification factor (a) and elliptic flow (b)
of $D$ mesons in Au+Au collisions at $\sqrt{s_{NN}}=200$~GeV, compared with STAR measurements~\cite{STARAuAuD0RAA2019,STARAuAuD0RAA2019HEPData,STARDv22017}.}
\label{fig:auau_benchmark}
\end{figure}

Figure~\ref{fig:auau_benchmark}(a) compares our calculated $D$-meson nuclear modification factor $R_{AA}$ to STAR data in Au+Au collisions~\cite{STARAuAuD0RAA2019}. Our calculation exhibits a broad maximum at intermediate $p_T$, followed by a gradual suppression toward higher transverse momenta. This behavior reflects a comparatively strong coupling of charm quarks to the medium: we adopt a spatial diffusion coefficient of $2\pi TD_s=1$, which implies substantial medium-induced energy loss, suppressing $R_{AA}$ at high $p_T$ and enhancing it at low $p_T$, as seen in the figure. We note that a quantitative description of $D$-meson $R_{AA}$ and $v_2$ over an extended $p_T$ range requires a temperature- and momentum-dependent $2\pi TD_s$~\cite{Xu:2017obm,GuoLiChen2023ML} rather than a constant value.

The corresponding elliptic flow $v_2$ is shown in Fig.~\ref{fig:auau_benchmark}(b) together with the STAR measurement~\cite{STARDv22017}. The calculation reproduces both the magnitude and the $p_T$ dependence of the data. The pronounced fluctuations in the highest-$p_T$ bins are due to limited Monte Carlo statistics. Overall, the framework captures the salient features of the experimental $R_{AA}$ and $v_2$, which provides a solid baseline for studying nuclear deformation effects.
For U+U collisions, we retain the identical parameter set for the heavy-quark evolution without any retuning, and focus on the relative modifications induced by the deformed nuclear geometry.

\subsection{Nuclear deformation effects}
\label{subsec:resultraa}

\begin{figure*}[htp]
\centering
\includegraphics[width=\textwidth]{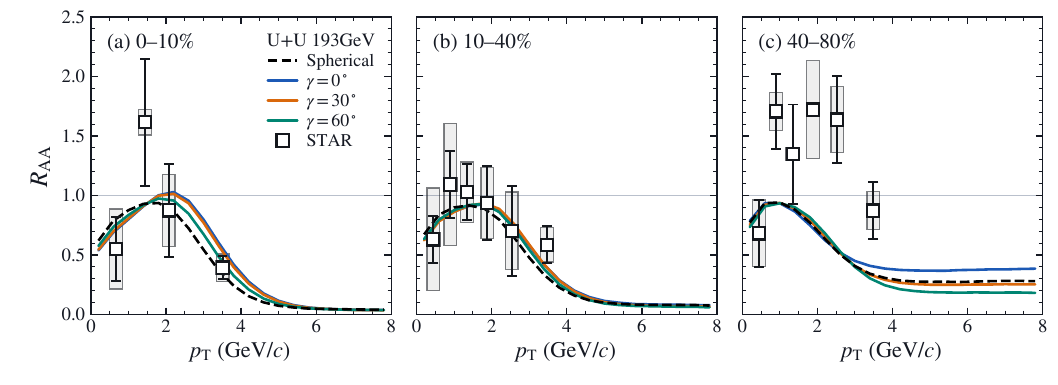}
\caption{Transverse-momentum dependence of the $D$-meson nuclear modification factor $R_{AA}$ in U+U collisions at $\sqrt{s_{NN}}=193$~GeV for (a) $0$--$10\%$, (b) $10$--$40\%$, and (c) $40$--$80\%$ centrality. The calculations are performed for the spherical reference and three deformed configurations with $\gamma=0^\circ$, $30^\circ$, and $60^\circ$, respectively. The square symbols represent preliminary results from the STAR Collaboration~\cite{Trzeciak2014}.}
\label{fig:raa}
\end{figure*}

Figure~\ref{fig:raa} presents the transverse-momentum dependence of the $D$-meson nuclear modification factor $R_{AA}$ in U+U collisions at $\sqrt{s_{NN}}=193$~GeV, for four nuclear configurations. In central and midcentral collisions, the calculations describe the experimental data well, exhibiting a characteristic maximum at $p_T=2$--$3$~GeV/$c$. In peripheral collisions (40--80\% centrality), the theoretical curves fall somewhat below the data points, which carry sizable uncertainties.

As apparent from Fig.~\ref{fig:raa}, the nuclear deformation characterized by $\gamma$ only mildly modifies the azimuthally averaged $R_{AA}$. Since varying $\gamma$ alters both the anisotropy and the overall geometry of the medium, the modest differences between the deformed configurations cannot be resolved with the present data of $R_{AA}$, given their sizable uncertainties.

\begin{figure*}[htp]
\centering
\includegraphics[width=\textwidth]{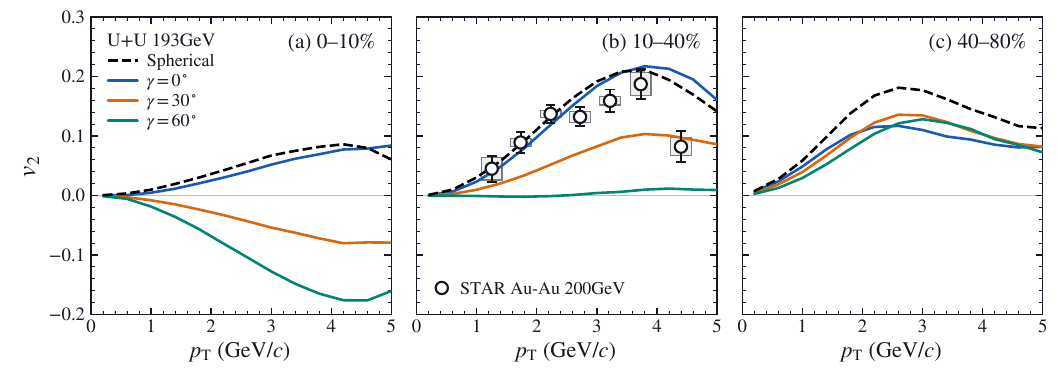}
\caption{Elliptic flow $v_2(p_T)$ of $D$ mesons relative to the fixed reaction plane in U+U collisions at $\sqrt{s_{NN}}=193$~GeV for (a) $0$--$10\%$, (b) $10$--$40\%$, and (c) $40$--$80\%$ centrality. The curves correspond to spherical and deformed configurations ($\gamma=0^\circ$, $30^\circ$, and $60^\circ$). STAR Au+Au data at $\sqrt{s_{NN}}=200$~GeV~\cite{STARDv22017} are shown in panel (b) for comparison.}
\label{fig:v2}
\end{figure*}

Figure~\ref{fig:v2} shows the $D$-meson elliptic flow for the four configurations. The configuration-to-configuration variations are considerably more pronounced than those for $R_{AA}$. In central (0--10\%) collisions, the spherical and $\gamma=0^\circ$ configurations produce a positive $v_2$, which originates from the interaction of the heavy quarks with the anisotropically expanding bulk medium. In contrast, the $\gamma=30^\circ$ and $60^\circ$ configurations lead to a negative $v_2$. This sign change is consistent with the initial entropy density profiles and the corresponding eccentricities $\varepsilon_2$ displayed in Fig.~\ref{fig:entropy_profiles}, supporting a geometric origin of the reversal. The magnitude of $v_2$, however, also reflects the subsequent diffusion and hadronization of the heavy quarks in the medium.

In midcentral (10--40\%) collisions, the spherical and $\gamma=0^\circ$ configurations again exhibit positive elliptic flow, whose magnitude is reduced for $\gamma=30^\circ$, while the $\gamma=60^\circ$ curve remains close to zero over the entire $p_T$ range. The latter is consistent with its small initial eccentricity, $\varepsilon_2=0.0188$, and reflects the interplay of nuclear deformation with the orientation-dependent overlap at a given impact parameter. Finally, in peripheral (40--80\%) collisions, $v_2$ remains positive for all four configurations, and its ordering does not follow the initial eccentricity in a simple manner. 

More generally, the centrality dependence of deformation effects in heavy-flavor observables encodes the combined influence of the initial anisotropy, the space--time evolution of the medium, and the finite relaxation rate of the charm quarks. Heavy-flavor flow is built up through repeated interactions with the medium and can therefore differ from the bulk response in both magnitude and momentum dependence~\cite{Nahrgang2015,PrinoRapp2016}.

\subsection{Geometric response of \texorpdfstring{$D$}{D} elliptic flow}
\label{subsec:resultresponse}

\begin{figure*}[htp]
\centering
\includegraphics[width=\textwidth]{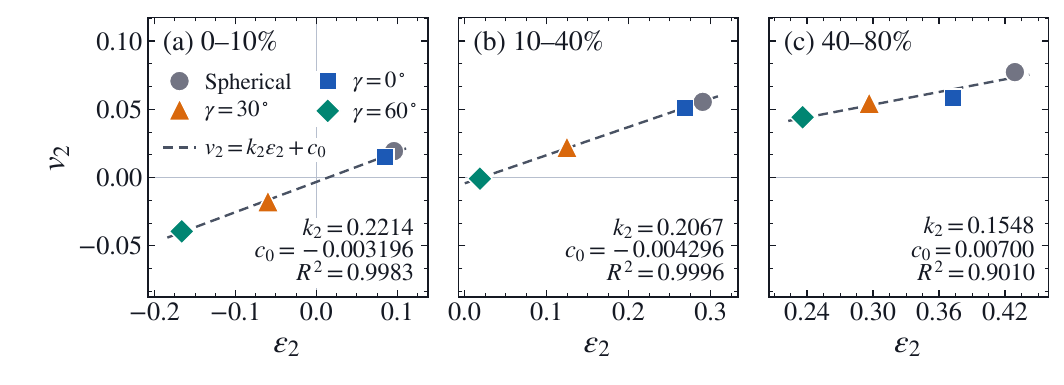}
\caption{Correlation between the yield-weighted $D$-meson elliptic flow $v_2$ integrated over $0\leq p_t<5.2$~GeV/$c$ and the signed initial eccentricity $\varepsilon_2$ in (a) $0$--$10\%$, (b) $10$--$40\%$, and (c) $40$--$80\%$ U+U collisions. The four symbols represent the spherical reference and the three deformed configurations ($\gamma=0^\circ$, $30^\circ$, and $60^\circ$). Dashed lines denote linear fits using Eq.~\eqref{eq:fit}.}
\label{fig:fit}
\end{figure*}

To quantify how the sign reversal manifests itself in integrated observables, we correlate the $D$-meson elliptic flow, integrated over $0\leq p_T<5.2$~GeV/$c$, with the signed initial eccentricity $\varepsilon_2$, assuming a linear response of the form $v_2=k_2\,\varepsilon_2+c_0$ (cf.~Eq.~\eqref{eq:fit}). Figure~\ref{fig:fit} displays this correlation for the three centrality classes, where each panel contains four points corresponding to the spherical reference and the three deformed configurations ($\gamma=0^\circ$, $30^\circ$, and $60^\circ$); the dashed lines represent the corresponding linear fits. As apparent from the figure, the final-state $D$-meson $v_2$ follows an approximately linear relation with the initial $\varepsilon_2$ over the full centrality range. Such an approximately linear response of heavy-flavor flow to the initial eccentricity has been found before in transport calculations~\cite{Nahrgang2015} and is also supported by measurements of $D$-meson $v_2$ under event-shape selection~\cite{ALICE:2018lao}.

\begin{figure*}[t]
\centering
\includegraphics[width=\textwidth]{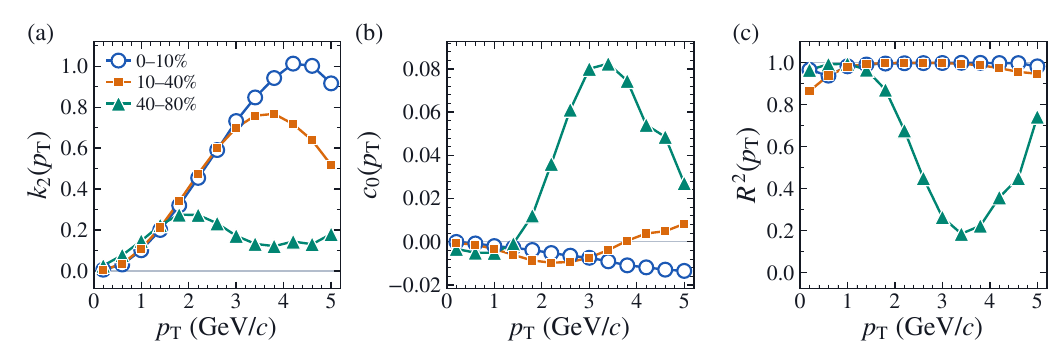}
\caption{Transverse-momentum dependence of (a) the fitted geometric-response slope $k_2(p_T)$, (b) the intercept $c_0(p_T)$, and (c) the coefficient of determination $R^2(p_T)$ for the three U+U centrality classes. At each $p_T$ bin, the linear fit is performed using the spherical reference and the three deformed configurations.}
\label{fig:response_pt}
\end{figure*}

The $p_T$-dependent response coefficients, $k_2(p_T)$ and $c_0(p_T)$, are shown in the left and middle panels of the Fig.~\ref{fig:response_pt}. The slope $k_2$ characterizes the efficiency with which the initial spatial anisotropy of the bulk medium, generated by the nuclear overlap and modified by deformation, is transferred into the anisotropic momentum distribution of the charm quarks. In central and mid-central collisions, $k_2(p_T)$ rises from small values at low $p_T$, reaches its maximum around $p_T\simeq4$ and $3.4$~GeV/$c$, respectively, and then decreases toward higher $p_T$; the latter trend reflects the finite relaxation rate of the charm quarks, which at high $p_T$ no longer fully follow the expansion of the medium~\cite{Nahrgang2015,PrinoRapp2016}. In peripheral collisions, $k_2$ is smaller overall and varies only weakly for $p_T\gtrsim2$~GeV/$c$. 

To check the reliability of the linear parametrization between $v_2$ and $\varepsilon_2$, a measure of the quality of the linear response is characterized with $R^2$, plotted in the right panel of the Figure~\ref{fig:response_pt}. The coefficient of determination remains close to unity over most of the $p_T$ range in central and midcentral collisions, but decreases appreciably at intermediate $p_T$ in peripheral collisions. This centrality-dependent behavior is consistent with the observation in Fig.~\ref{fig:v2} that the configuration ordering of $v_2$ does not follow the initial eccentricity in a simple manner in peripheral U+U collisions, and further supports treating the response coefficients as descriptive rather than universal.

\section{Summary}\label{sec:summary}

We have investigated $D$-meson production in U+U collisions at $\sqrt{s_{NN}}=193$~GeV using deformed Woods--Saxon densities, optical-Glauber initial conditions, viscous hydrodynamics, and Langevin transport followed by a simplified coalescence prescription. A spherical reference and three deformed configurations with $\gamma=0^\circ$, $30^\circ$, and $60^\circ$ were compared at fixed impact parameters and fixed nuclear orientations.
Within this setup, the signed reaction-plane $v_2$ responds noticeably more strongly to the nuclear configuration than the $R_{AA}$ does. In central collisions, changing $\gamma$ reverses the sign of the initial eccentricity, which leads to a corresponding reversal of the $D$-meson elliptic flow. In midcentral collisions, the $\gamma=60^\circ$ configuration yields a strongly reduced $v_2$, reflecting the near-vanishing initial eccentricity. The deformation-induced modifications of $R_{AA}$, by contrast, are comparatively modest, with the clearest separation appearing at high $p_T$ in peripheral collisions.

For $0\leq p_T<5.2$~GeV/$c$, the four configurations follow an approximately linear relation between $v_2$ and the signed initial eccentricity $\varepsilon_2$ in central and midcentral collisions, while the correlation weakens in peripheral collisions. The fitted slope, $k_2$, varies with both transverse momentum and centrality. Our results thus indicate that heavy-quark diffusion transmits deformation-induced geometric information to the final state, but not through a single momentum-independent eccentricity-scaling coefficient. The signed open-charm elliptic flow is therefore a useful observable for studying this transmission within transport-model calculations. Quantitative comparisons with experimental data will require random nuclear orientations, event-by-event fluctuations, centrality averaging, and the inclusion of fragmentation contributions.

\begin{acknowledgments}
This work is supported by the National Natural Science Foundation of China (NSFC) under Grant No.~12575149.
\end{acknowledgments}

\bibliographystyle{apsrev4-2}
\bibliography{refs}
\end{document}